\documentclass[aps,prd,nofootinbib]{revtex4}

\usepackage{graphicx}
\usepackage{float}
\usepackage{color}

\usepackage{amsmath}

\usepackage{amssymb}

\usepackage[colorlinks=true,
citecolor=red,
linkcolor=red,
urlcolor=red]{hyperref}

\begin{document}
\title{ Black bounce in Brans--Dicke theory}
\author{H. Pourjavadi$^1$}\email{hadi.purjavadi@gmail.com}
\author{K. Atazadeh$^1$}\email{atazadeh@azaruniv.ac.ir}
\author{H. Moradpour$^2$}\email{h.moradpour@riaam.ac.ir}
\affiliation{$^1$Department of Physics, Azarbaijan Shahid Madani University, Tabriz, 53714-161 Iran\\
$^2$ Research Institute for Astronomy and Astrophysics of Maragha (RIAAM), University of Maragheh, 55136-553, Maragheh, Iran}

\begin{abstract}
We consider the realization of regular spacetimes, {\it i.e.}, geometries free from curvature singularities, within the framework of Brans-Dicke (BD) gravity. In particular, we consider two classes of regular black hole and black bounce geometries, namely the Bardeen-type black bounce and the Simpson-Visser solution, to identify suitable matter sources capable of supporting these configurations. By coupling the scalar field \(\phi(r)\) to a nonlinear electrodynamic source in the absence of ordinary matter, the BD field equations are derived, and, upon subtracting the temporal and radial components, a second-order differential equation for the scalar field is obtained which, under the assumption that the field remains finite at infinity, leads to an exact and explicit solution. This solution shows that, provided \(\omega\neq-1\) and \(\omega>-\tfrac{3}{2}\), the scalar field is regular, positive, and well-behaved throughout the spacetime, and that the effective gravitational coupling \(G_{\rm eff}\sim 1/\phi(r)\) also takes physically reasonable values.
The analysis of the null energy condition, both outside and inside the event horizon, for the Simpson--Visser and Bardeen models shows that this condition is systematically violated and---since the electrodynamic Lagrangian does not appear in the expressions for \(\rho+p_{r}\)---the sole agent responsible for this violation is the scalar field, which plays the role of a ``phantom'' field.
\end{abstract}
\maketitle

\section{Introduction}

The pursuit of eliminating the curvature singularities predicted by the Penrose-Hawking singularity theorems led to the development of the concept of a \emph{regular black hole}. The historical turning point was the 1968 proposal \cite{Bardeen1968}, in which the divergent central curvature singularity was replaced by a de~Sitter core. The idea that gravitational collapse could form an event horizon without reaching infinite density inspired the search for a broad family of nonsingular spacetimes within general relativity and beyond. Nevertheless, many early models lacked a unifying simple principle and were constructed on a case-by-case basis.

A contribution toward a more systematic treatment of regular solutions was made in \cite{Bolokhov2012,rodrigues2023source,atazadeh,canate2022black,lobo2021novel, bronnikov2008cold, bronnikov2024regular} where a phantom scalar field \(\phi\) (with negative kinetic energy) was coupled to a magnetic field in four-dimensional general relativity. This construction yielded a family of static, spherically symmetric metrics of the form
\begin{equation} \label{1}
ds^{2} = -f(r)dt^{2} + \frac{dr^{2}}{f(r)} + \Sigma^{2}(r)d\Omega^{2},
\end{equation}
where \(\Sigma(r)\) is the areal radius and the scalar field satisfies a nonlinear wave equation. The solutions interpolate continuously between traversable wormholes, which possess a throat but no horizon, and \emph{black universes}---configurations in which an expanding cosmology replaces the classical singularity behind the event horizon. By showing that regular geometries can be realized with a combination of phantom and electromagnetic fields, this work broadened the possible matter sources supporting singularity-free black holes and prepared the ground for more unified treatments.

Simpson and Visser conducted a more detailed study of \emph{black bounce} framework in \cite{SimpsonVisser2019,bronnikov2022field}. This model is elegantly minimal and profoundly unifying. Its core is a straightforward regularization of the Schwarzschild spacetime obtained by the replacement
\[
r \;\to\; \Sigma(r) = \sqrt{r^{2}+a^{2}}
\]
in the metric components, where \(a\) is a regularization parameter with dimensions of length. The resulting line element reads
\begin{equation}\label{2}
ds^{2} = -\Bigl(1-\frac{2m}{\sqrt{r^{2}+a^{2}}}\Bigr)dt^{2} + \Bigl(1-\frac{2m}{\sqrt{r^{2}+a^{2}}}\Bigr)^{-1}dr^{2} + \left(r^{2}+a^{2}\right)\left(d\theta^{2}+\sin^{2}\theta \, d\varphi^{2}\right), \tag{2}
\end{equation}
as written down in \cite{SimpsonVisser2019}.
This substitution guarantees that, as long as \(a\neq0\), the minimum of the areal radius \(\Sigma(r)\) is \(a\) and never reaches zero, thereby preventing the formation of curvature singularities. Remarkably, the metric interpolates between three fundamentally different geometries, unifying them as limits of a single continuous family of spacetimes.
\\
Depending on the value of the parameter \(a\) relative to \(2m\), the metric describes three distinct regimes controlled by the sign of the component \(g_{tt}\). First, in the absence of the regularization parameter (\(a=0\)), the spacetime reduces to the standard Schwarzschild metric with a singularity at \(r=0\). Second, when \(a<2m\), the function \(g_{tt}\) has two real roots that mark an outer and an inner event horizon, and the spacetime describes a \emph{regular black hole}. In this regime, the surface \(r=0\) is spacelike and represents a \emph{bounce} into a future universe rather than a singularity \cite{SimpsonVisser2019}. This feature becomes apparent from an extended Kruskal--Szekeres analysis, where the Schwarzschild singularity is replaced by a spacelike surface that prevents infinite curvature. Third, at the critical value \(a=2m\), the two horizons merge into a single degenerate (extremal) horizon. Here \(r=0\) becomes a null surface and the spacetime turns into a \emph{one-way wormhole}, traversable only from one side. Finally, for \(a>2m\), the function \(g_{tt}\) has no real roots and the event horizon disappears altogether. In this regime \(r=0\) is a timelike surface that forms a \emph{throat} with minimal area \(4\pi a^{2}\).
This case corresponds to a fully traversable two-way wormhole of the Morris-Thorne type, allowing bidirectional travel between two asymptotically flat regions of spacetime \cite{SimpsonVisser2019}.

The analysis of the stress energy tensor in this model is essential for understanding the stability and the nature of the matter supporting the geometry. The energy density and the principal pressures are derived analytically from the Einstein field equations. Their behavior near the throat is particularly revealing, as it determines what kind of matter is required to sustain the configuration. Examining the null energy condition shows that, for any \(a\neq0\), the condition is violated at and near the throat. This violation---manifested in the combination of energy density and radial pressure---is an unavoidable feature shared by all classical traversable wormholes, indicating that \emph{exotic matter} is necessary to keep the throat open and prevent its collapse into a singularity. The original analysis thoroughly treats all three regimes (black hole, one-way wormhole, two-way wormhole) and confirms the continuous presence of exotic matter across the entire family.

The model also offers intriguing astrophysical predictions that could be tested with future high-precision observations. The surface gravity, computed for the regime where horizons are present, decreases smoothly from the Schwarzschild value \(1/(4m)\) as \(a\) increases, reaching exactly zero at the critical value \(a=2m\)---which corresponds to an extremal horizon with vanishing Hawking temperature. The location of the unstable photon sphere, obtained from the effective potential minimum for massless particles, starts at \(r=3m\) for \(a=0\) and gradually shifts inward as the regularization parameter grows. This deviation from the Schwarzschild photon sphere could provide a distinct observational signature in black hole shadows and very-long-baseline interferometry (VLBI) images of event horizons, opening a potential empirical window to distinguish regular black holes from their classical counterparts.
\\
The paper is sectionalized as follows. Firstly, we provide a brief review of BD gravity, focusing on its field equations in section II. Subsequently, in sections III, we explore the Simpson-Visser solution and the Bardeen-type black bounce within the framework of the BD gravity. In section IV, we consider the analysis of the null energy conditions associated with these solution, and also we plot null energy conditions versus $r$ and BD parameter, $\omega$ and also in section V the qualitative behaviour of the Lagrangian function \(\mathcal{L}(r)\) and the potential \(V(r)\) in terms of the admissible parameter ranges. Finally, we close the paper with conclusions in section VI.


\section{Brans--Dicke Theory}

The search for an alternative to general relativity that fully incorporates Mach's principle culminated in 1961, when a relativistic theory of gravitation was proposed in which the Newtonian ``constant'' becomes a dynamical field \cite{BransDicke1961}. In the BD framework, the spacetime metric is supplemented by a universal scalar field \(\phi\) such that the effective gravitational coupling is inversely proportional to \(\phi\); this introduces a dimensionless parameter \(\omega\) that measures the degree to which the theory deviates from Einstein's general relativity, the latter being recovered in the limit \(\omega\to\infty\) \cite{BransDicke1961, Dicke1962}. The defining action of the theory, written in the Jordan frame\cite{JordanBrans}, is
\begin{equation}\label{3}
S = \frac{1}{16\pi} \int d^4x \sqrt{-g} \left( \phi R - \frac{\omega}{\phi} g^{\mu\nu} \partial_\mu \phi \,\partial_\nu \phi \right) + S_m(g_{\mu\nu},\phi). \tag{3}
\end{equation}
In this action \(R\) is the Ricci scalar and \(\omega\) the dimensionless BD parameter and where the matter fields couple only to the metric \(g_{\mu\nu}\), guaranteeing the weak equivalence principle \cite{BransDicke1961, Weinberg1972}.
Variation with respect to the metric and the scalar field yields, respectively, the generalized Einstein field equations
\begin{equation}\label{4}
G_{\mu\nu} = \frac{8\pi}{\phi} T_{\mu\nu} + \frac{\omega}{\phi^2}\Bigl(\nabla_\mu\phi\nabla_\nu\phi - \tfrac{1}{2}g_{\mu\nu}\nabla^\alpha\phi\nabla_\alpha\phi\Bigr) + \frac{1}{\phi}\bigl(\nabla_\mu\nabla_\nu\phi - g_{\mu\nu}\Box\phi\bigr), \tag{4}
\end{equation}
and the wave equation for scalar field is given by
\begin{equation}\label{5}
\Box\phi = \frac{8\pi}{3+2\omega} T, \tag{5}
\end{equation}
in which \(T\) is the trace of the matter stress--energy tensor \cite{BransDicke1961, Weinberg1972}. This structure shows that wherever matter is present (\(T \neq 0\)), the scalar field is excited, so inertial masses are influenced by the distribution of matter throughout the universe, exactly as Mach had envisioned. The idea of a varying gravitational constant had been explored earlier in the work of Jordan and his collaborators, and the model is therefore often referred to as the Jordan--Brans--Dicke theory \cite{JordanBrans}. At the classical level, the theory obeys the weak equivalence principle but violates the strong equivalence principle, leading to measurable consequences such as the Nordtvedt effect and time-dependent corrections to Keplerian orbits \cite{Nordtvedt1968}. Early solar system tests, particularly the high precision measurement of the Shapiro time delay by the Cassini spacecraft, placed the stringent lower bound \(\omega>4\times10^{4}\), closely aligning the theory with general relativity at low energies \cite{Cassini2003}. Concurrently, analyses of millisecond pulsar timing and light deflection further tightened the allowed parameter space, challenging the viability of a significant cosmological role for the BD scalar \cite{Stairs2003}. Despite the strong local constraints, the theory experienced a revival in the 1980s and 1990s when it was recognized that scalar--tensor theories arise naturally as the low-energy limit of Kaluza--Klein compactifications and string theory, where the dilaton field plays the role of the BD scalar \cite{CallanDamour}. More recently, the detection of gravitational wave events by the LIGO--Virgo collaboration has offered a new channel to probe BD gravity; for instance, the neutron star--black‑hole merger GW200115 has been used to set independent, albeit less stringent, constraints on the coupling parameter through the extra dipole radiation predicted by the theory \cite{TanNiu}. In summary, the BD field equations remain the prototype for scalar--tensor modifications of gravity, serving as a phenomenological testing ground and as a bridge to the gravitational sector of a quantum consistent unified theory.


\section{Field Equations with a nonlinear electrodynamic source}

We look more closely at  black bounces in the BD gravity. First we rewrite the action of interest. In this work we consider a nonlinear electrodynamic source together with the scalar field \(\phi(r)\) and no ordinary matter. Hence, in Eq.(\ref{3}) , instead of the general term \(S_m\), we have \(S_{EM}\), so that
\begin{equation}\label{6}
S_{EM} = \int \sqrt{-g}\,d^{4}x\,\mathcal{L}(\mathcal{F}). \tag{6}
\end{equation}
Here \(\mathcal{L}(\mathcal{F})\) is the electrodynamic Lagrangian, an arbitrary function of the electromagnetic scalar \(\mathcal{F}=\tfrac{1}{4}F^{\mu\nu}F_{\mu\nu}\).

The action now takes the following form as
\begin{equation}\label{7}
S = \frac{1}{16\pi}\int d^{4}x\sqrt{-g}\Bigl[\phi R - \frac{\omega}{\phi}g^{\mu\nu}\nabla_{\mu}\phi\,\nabla_{\nu}\phi - V(\phi) + 16\pi\,\mathcal{L}(\mathcal{F})\Bigr]. \tag{7}
\end{equation}
 Varying the action with respect to \(g^{\mu\nu}\) gives the field equations
\begin{equation}\label{8}
G^{\mu}_{\nu} = \frac{8\pi}{\phi}T^{\mu}_{\nu}[\mathcal{F}] + \frac{\omega}{\phi^{2}}\Bigl(\nabla^{\mu}\phi\,\nabla_{\nu}\phi - \tfrac{1}{2}\delta^{\mu}_{\nu}\nabla^{\alpha}\phi\,\nabla_{\alpha}\phi\Bigr) + \frac{1}{\phi}\Bigl(\nabla^{\mu}\nabla_{\nu}\phi - \delta^{\mu}_{\nu}\Box\phi\Bigr) - \delta^{\mu}_{\nu}\frac{V(\phi)}{2\phi}.\tag{8}
\end{equation}
where \(T^{\mu}_{\nu}[\mathcal{F}]\) is the electromagnetic energy--momentum tensor.
Varying the action with respect to the field \(\phi\) yields
\begin{equation}\label{9}
\Box\phi = \frac{1}{2\omega+3}\Bigl(8\pi T[\mathcal{F}] + \phi\frac{dV(\phi)}{d\phi} - 2V(\phi)\Bigr). \tag{9}
\end{equation}
Note that in this study the BD scalar field depends only on the radial coordinate, {\it i.e.} \ \(\phi=\phi(r)\).
Our desired metrics to study, which are spherically symmetric and suitable for describing a regular black hole, first one
is so-called Simpson--Visser model, \(f(r)\) and \(\Sigma(r)\) are defined as \cite{SimpsonVisser2019}
\begin{equation}\label{10}
f(r) = 1 - \frac{2m}{\sqrt{r^{2}+a^{2}}}, \qquad \Sigma(r) = \sqrt{r^{2}+a^{2}}. \tag{10}
\end{equation}

The second metric to consideration is Bardeen-type black bounce line element that is provided by the metric  (\ref{1}), along with the functions:
\begin{equation}\label{11}
     f(r)=1-\frac{2mr^{2}}{(r^{2}+a^{2})^{3/2}} ~~~~~~~ and~~~~~\Sigma (r)=\sqrt{r^{2}+a^{2}}.\tag{11}
 \end{equation}

To Continue first we introduce the components of the nonlinear electromagnetic energy--momentum tensor.
Since our metric depends only on the radial coordinate, the only non-zero component of the Maxwell--Faraday tensor is \(F_{\theta\varphi}=q\sin\theta\) (where \(q\) is the magnetic charge). Owing to the antisymmetry of the Maxwell tensor (\(F_{\theta\varphi}=-F_{\varphi\theta}\)) in the metric (\ref{1}), we have \(\mathcal{F}=\tfrac{1}{4}F^{\mu\nu}F_{\mu\nu}=\frac{q^{2}}{2\Sigma^{4}}\).
The components of the nonlinear energy--momentum tensor are obtained as
\begin{equation}\label{12}
T^{\mu}_{\nu}[\mathcal{F}] = \delta^{\mu}_{\nu}\mathcal{L} - \mathcal{L}_{\mathcal{F}}\mathcal{F}, \qquad \Bigl(\mathcal{L}_{\mathcal{F}}=\frac{d\mathcal{L}}{d\mathcal{F}}\Bigr).\tag{12}
\end{equation}
If we had assumed \(\mathcal{L}=\mathcal{F}\), we would have obtained \(T^{\mu}_{\mu}[\mathcal{F}]=0\).

Equation (\ref{12}) can be written as a diagonal matrix:
\begin{equation}\label{13}
T^{\mu}_{\nu}[\mathcal{F}] = \operatorname{diag}\bigl(\mathcal{L}(\mathcal{F}),\;\mathcal{L}(\mathcal{F}),\;\mathcal{L}(\mathcal{F})-2\mathcal{L}_{\mathcal{F}}\mathcal{F},\;\mathcal{L}(\mathcal{F})-2\mathcal{L}_{\mathcal{F}}\mathcal{F}\bigr). \tag{13}
\end{equation}
The components of the Einstein tensor \(G^{\mu}_{\nu}\) are
\begin{align}
\label{14} G^{t}_{t} &= \frac{f'\Sigma'}{\Sigma} + \frac{f(\Sigma')^{2}}{\Sigma^{2}} + \frac{2f\Sigma''}{\Sigma} - \frac{1}{\Sigma^{2}}, \tag{14}\\
\label{15} G^{r}_{r} &= \frac{f'\Sigma'}{\Sigma} + \frac{f(\Sigma')^{2}}{\Sigma^{2}} - \frac{1}{\Sigma^{2}}, \tag{15}\\
\label{16} G^{\theta}_{\theta} = G^{\varphi}_{\varphi} &= \frac{1}{2}f'' + \frac{f'\Sigma'}{\Sigma} + \frac{f\Sigma''}{\Sigma}, \tag{16}
\end{align}
where a prime denotes differentiation with respect to the radial coordinate \(r\).

The field equations (\ref{8}) then become
\begin{align}
\label{17} G^{t}_{t} &= \frac{8\pi}{\phi}\mathcal{L} - \frac{\omega}{2\phi^{2}}f(\phi')^{2} + \frac{1}{\phi}\Bigl(-f\phi'' - \tfrac{1}{2}f'\phi' - \frac{2f\Sigma'\phi'}{\Sigma}\Bigr) - \frac{V(\phi)}{2\phi}, \tag{17}\\
\label{18} G^{r}_{r} &= \frac{8\pi}{\phi}\mathcal{L} + \frac{\omega}{2\phi^{2}}f(\phi')^{2} + \frac{1}{\phi}\Bigl(-\tfrac{1}{2}f'\phi' - \frac{2f\Sigma'\phi'}{\Sigma}\Bigr) - \frac{V(\phi)}{2\phi}, \tag{18}\\
\label{19} G^{\theta}_{\theta} = G^{\varphi}_{\varphi} &= \frac{8\pi}{\phi}\bigl(\mathcal{L}-2\mathcal{F}\mathcal{L}_{\mathcal{F}}\bigr) - \frac{\omega}{2\phi^{2}}f(\phi')^{2} + \frac{1}{\phi}\Bigl(-f\phi''-f'\phi' - \frac{f\Sigma'\phi'}{\Sigma}\Bigr) - \frac{V(\phi)}{2\phi}. \tag{19}
\end{align}
Equation (\ref{9}) gives the scalar-field equation
\begin{equation}\label{20}
f\phi'' + \Bigl(f' + \frac{2f\Sigma'}{\Sigma}\Bigr)\phi' = \frac{1}{3+2\omega}\Bigl(32\pi\bigl(\mathcal{L}-\mathcal{F}\mathcal{L}_{\mathcal{F}}\bigr) + \phi\frac{dV}{d\phi} - 2V(\phi)\Bigr). \tag{20}
\end{equation}
To obtain an explicit form of the function \(\phi(r)\), we subtract Eq.(\ref{13}) from Eq. (\ref{12}), arriving at
\begin{equation}\label{21}
\frac{d^{2}}{dr^{2}}\phi(r) = \frac{-\dfrac{2\bigl(\frac{d^{2}}{dr^{2}}\Sigma(r)\bigr)\phi(r)^{2}}{\Sigma(r)} - \omega\bigl(\frac{d}{dr}\phi(r)\bigr)^{2}}{\phi(r)}. \tag{21}
\end{equation}
If we explicitly know the forms of \(f(r)\) and \(\Sigma(r)\), the differential equation (\ref{21}) can be solved.

Substituting (\ref{10}) into (\ref{21}) gives
\begin{equation}\label{22}
\frac{d^{2}}{dr^{2}}\phi(r) = \frac{\dfrac{2\bigl(-\sqrt{a^{2}+r^{2}}+2m\bigr)a^{2}\phi(r)^{2}}{(a^{2}+r^{2})^{2}\bigl(\sqrt{a^{2}+r^{2}}-2m\bigr)} - \omega\bigl(\frac{d}{dr}\phi(r)\bigr)^{2}}{\phi(r)}. \tag{22}
\end{equation}
To solve this equation, we assume that the function approaches a finite value as \(r\to\infty\). A solution of Eq.(\ref{22}) is
\begin{equation}\label{23}
\phi(r) = C\left(\frac{\sqrt{a^{2}+r^{2}}\,\sin\!\Bigl(\sqrt{2\omega+3}\,\arctan\!\bigl(\tfrac{a}{r}\bigr)\Bigr)}{a\sqrt{2\omega+3}}\right)^{\frac{1}{1+\omega}}, \tag{23}
\end{equation}
where the constant \(C\) is the asymptotic value of the field. We have thus obtained an exact explicit solution for the BD scalar field. As \(r\to\infty\), the field approaches the constant \(C\). The parameter \(\omega\) determines the behaviour of this field and consequently the evolution of other important parameters such as the Lagrangian and the potential. Since Eq.(\ref{21}) depends on the \(\Sigma(r)\), it is valid for both the Simpson--Visser model and  Bardeen models.

We must note that \(\omega\neq-1\), since in Eq.(\ref {23}) it would cause a singularity. Another important point concerning \(\omega\) is that, for the scalar field to be positive and mathematically well-behaved, one must require \(-\tfrac{3}{2}<\omega\) (with \(\omega\neq-1\)). Within this range the scalar field is positive for all real \(r\), and the effective gravitational coupling \(G_{\rm eff}\sim 1/\phi(r)\) takes physically reasonable values. The behavior of BD scalar field as function of $r$ is plotted in figure 1.

\begin{figure}[H]
\centering
 \includegraphics[width=0.3\textwidth]{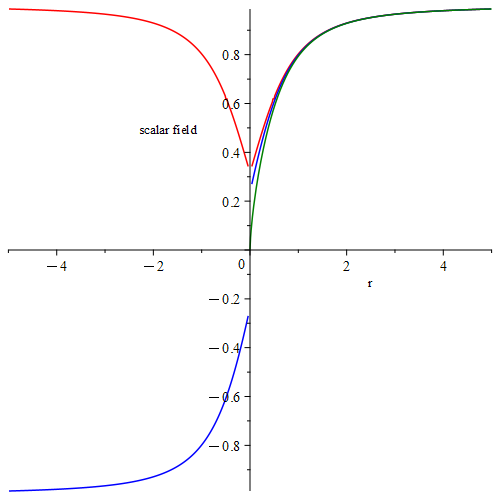}
\caption{The scalar field for \(a=1\) and \(\omega=0\) (blue), \(\omega=-0.5\) (red), and \(\omega=0.5\) (green).}
\label{scalar}
\end{figure}


\section{Null Energy Conditions}

Energy conditions are a set of mathematical inequalities imposed on the stress--energy tensor \(T^{\mu}_{\nu}\) \cite{Visser1995}.
We wish to examine the null energy condition (NEC),
\begin{equation}\label{24}
\text{NEC}\;\Rightarrow\;\rho + p_{i}\ge 0, \tag{24}
\end{equation}
where \(\rho\) is the energy density, identified with \(-T^{t}_{t}\), and \(p_{i}\) are the principal pressures; the radial pressure is \(p_{r}=T^{r}_{r}\) and the angular pressures are \(p_{\theta}=T^{\theta}_{\theta}=T^{\varphi}_{\varphi}\). We first consider two regions: outside the event horizon and inside the event horizon. In this work we will consider that the parameter $a$ is the magnetic charge.

\subsection{Outside the event horizon.}

In this region \(\sqrt{a^{2}+r^{2}}>2m\) and the stress--energy tensor is arranged as
\[
T^{\mu}_{\nu} = \operatorname{diag}(-\rho,\,p_{r},\,p_{\theta},\,p_{\varphi}) = \operatorname{diag}(-T^{t}_{t},\,T^{r}_{r},\,T^{\theta}_{\theta},\,T^{\varphi}_{\varphi}).
\]
Using Eqs.(\ref{17}) and (\ref{18}), the inequality (\ref{24}) becomes
\begin{equation}\label{25}
\rho + p_{r} = \frac{f(r)}{8\pi}\Bigl(\frac{\phi'^{2}\omega}{\phi} + \phi''\Bigr). \tag{25}
\end{equation}
Imposing the Simpson--Visser conditions gives
\begin{equation}\label{26}
\rho + p_{r} = -\phi(r)\,\frac{a^{2}\bigl(\sqrt{a^{2}+r^{2}}-2m\bigr)}{4\pi(a^{2}+r^{2})^{5/2}}. \tag{26}
\end{equation}
Since \(\sqrt{a^{2}+r^{2}}>2m\) and the scalar field is positive for all admissible values of \(\omega\), the right-hand side is negative; the NEC is violated in this region (see figure \ref{NEC}).

For the Bardeen model \cite{Bardeen1968}, where \(f(r)=1-\frac{2mr^{2}}{(r^{2}+a^{2})^{3/2}}\), one finds
\begin{equation}\label{27}
\rho + p_{r} = -\frac{\phi(r)\,a^{2}\bigl((a^{2}+r^{2})^{3/4}-2mr^{2}\bigr)}{4\pi(a^{2}+r^{2})^{11/4}}. \tag{27}
\end{equation}
Here again the NEC is violated.

\subsection{Inside the event horizon.}

In this region \(\sqrt{a^{2}+r^{2}}<2m\), and the stress--energy tensor is arranged as
\[
T^{\mu}_{\nu} = \operatorname{diag}(-\rho,\,p_{r},\,p_{\theta},\,p_{\varphi}) = \operatorname{diag}(-T^{r}_{r},\,T^{t}_{t},\,T^{\theta}_{\theta},\,T^{\varphi}_{\varphi}).
\]
Note that inside the event horizon the temporal and radial coordinates interchange their timelike/spacelike character. Carrying out the calculation gives
\begin{equation}\label{28}
\rho + p_{r} = -\frac{f(r)}{8\pi}\Bigl(\frac{\phi'^{2}\omega}{\phi} + \phi''\Bigr). \tag{28}
\end{equation}
For the Simpson--Visser model this yields
\begin{equation}\label{29}
\rho + p_{r} = \phi(r)\,\frac{a^{2}\bigl(\sqrt{a^{2}+r^{2}}-2m\bigr)}{4\pi(a^{2}+r^{2})^{5/2}}. \tag{29}
\end{equation}
Because \(\sqrt{a^{2}+r^{2}}<2m\) inside the horizon, this expression remains negative; the NEC is violated.

For the Bardeen model the result is
\begin{equation}\label{30}
\rho + p_{r} = \frac{\phi(r)\,a^{2}\bigl((a^{2}+r^{2})^{3/4}-2mr^{2}\bigr)}{4\pi(a^{2}+r^{2})^{11/4}}. \tag{30}
\end{equation}
The NEC is violated here as well.

We therefore conclude that the null energy condition is violated both inside and outside the event horizon for the Simpson--Visser and Bardeen models. Violation of the NEC is sufficient to imply violation of the remaining energy conditions \cite{Visser1995}.

One can identify the contributions of the scalar field and the NLED source to the energy-condition violation. In Eqs.(\ref{25}) and (\ref{28}) the Lagrangian--- {\it i.e.} \ the NLED contribution---does not appear. In other words, the only agent that violates the energy conditions is the scalar field. The scalar field can thus act as a ``phantom'' and relieve ordinary matter of the need to violate the energy conditions.

\begin{figure}[H]
\centering
 \includegraphics[width=0.3\textwidth]{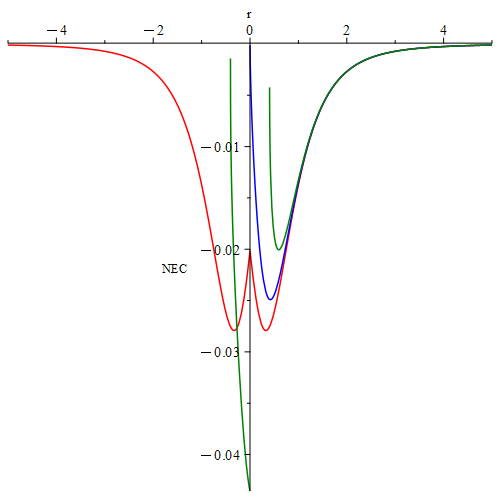}
\caption{NEC plotted for \(\omega=-0.5\) (red), \(\omega=0.5\) (blue), and \(\omega=2\) (green), with \(a=1\) and \(m=0.1\).}
\label{NEC}
\end{figure}

From the viewpoint of Mach's principle, the scalar field enforces the geometry of this structure. Equation (\ref{23}) arose from solving the system of equations, and we see how its substitution into the energy conditions reveals the scalar-field contribution.
\\
The Morris--Thorne traversable wormhole \cite{MorrisThorne1988, MorrisThorneYurtsever1988} is a suitable example for examining the energy conditions. If we examine the case \(a>2m\) in Eq.(\ref{26}), the violation of the null energy condition is clearly visible. Violation of the NEC guarantees that the wormhole throat remains open and that two-way passage is possible. In Figure (\ref{NEC}) ,the violation of the NEC for the Morris--Thorne  wormhole is evident.

\section{Analysis of \(V(r)\) and \(\mathcal{L}(r)\)}

\begin{figure}[H]
\centering
 \includegraphics[width=0.3\textwidth]{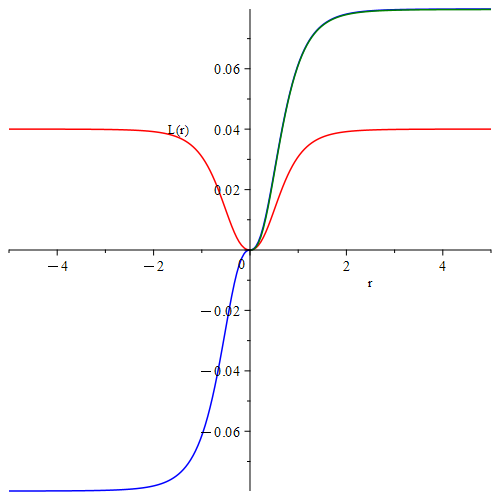}
\caption{The function \(\mathcal{L}(r)\) in the Simpson--Visser model for \(a=m=1\) and \(\omega=0\) (blue), \(\omega=-0.5\) (red), and \(\omega=0.5\) (green).}
\label{L_SV}
\end{figure}

\begin{figure}[H]
\centering
 \includegraphics[width=0.3\textwidth]{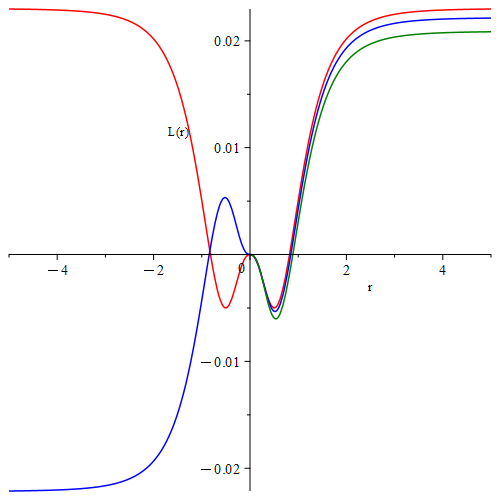}
\caption{The function \(\mathcal{L}(r)\) in the Bardeen-type model for \(a=m=1\) and \(\omega=-0.5\) (red), \(\omega=0\) (blue), and \(\omega=0.5\) (green).}
\label{L_Bardeen}
\end{figure}

To investigate \(V(r)\) and \(\mathcal{L}(r)\), one can obtain \(\frac{d\mathcal{L}}{dr}\) by subtracting Eq.(\ref{19}) from Eq.(\ref{17}). For the Simpson--Visser model,
\begin{equation}\label{31}
\frac{d}{dr}\mathcal{L}(r) = -\frac{r\Bigl(\bigl((a^{2}+r^{2})^{3/2}-3a^{2}m-3mr^{2}\bigr)r\bigl(\tfrac{d}{dr}\phi(r)\bigr) - 3\phi(r)a^{2}m\Bigr)}{4\pi(a^{2}+r^{2})^{7/2}}, \tag{31}
\end{equation}
and for the Bardeen model,
\begin{equation}\label{32}
\frac{d}{dr}\mathcal{L}(r) = -\frac{\Bigl(\bigl((a^{2}+r^{2})^{5/2}+2a^{4}m-a^{2}mr^{2}-3mr^{4}\bigr)r\bigl(\tfrac{d}{dr}\phi(r)\bigr) + 2a^{2}\bigl(a^{2}-\tfrac{13r^{2}}{2}\bigr)m\phi(r)\Bigr)r}{4\pi(a^{2}+r^{2})^{9/2}}. \tag{32}
\end{equation}
Integration of these equations does not lead to an explicit closed form for \(\mathcal{L}(r)\). Nevertheless, one can examine their behaviour within the specified ranges by means of the integral function.Figure \ref{L_SV} shows   \(\mathcal{L}(r)\) as a  function of $r$   for Simpson-Visser black bounce, while Figure \ref{L_Bardeen} shows the corresponding quantity for the Bardeen-type model.

\begin{figure}[H]
\centering
 \includegraphics[width=0.3\textwidth]{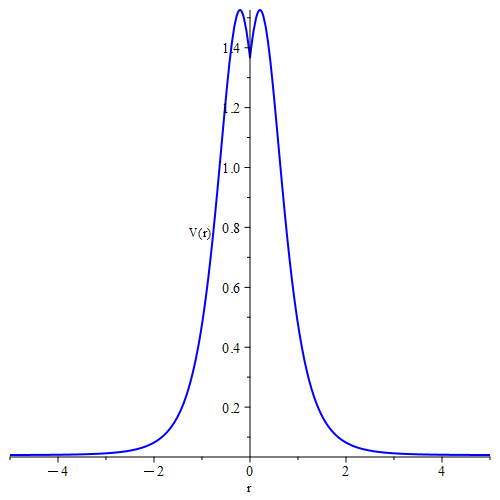}
\caption{The potential \(V(r)\) in the Simpson--Visser model for \(a=m=1\) and \(\omega=-0.5\). Note: \(16\pi=1\).}
\label{V_SV}
\end{figure}

\begin{figure}[H]
\centering
 \includegraphics[width=0.3\textwidth]{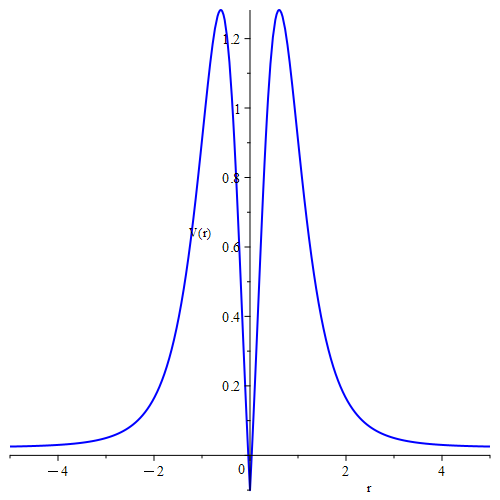}
\caption{The potential \(V(r)\) in the Bardeen model for \(a=m=1\) and \(\omega=-0.5\). Note: \(16\pi=1\).}
\label{V_Bardeen}
\end{figure}

Substituting the integral function into the field equations---for instance, into the time component---the potential is also accessible as a combination of known functions and the integral function:
\begin{equation}\label{33}
\begin{aligned}
V(r) = {} & -\frac{4\phi(r)f(r)\bigl(\tfrac{d^{2}}{dr^{2}}\Sigma(r)\bigr)}{\Sigma(r)} - 2\bigl(\tfrac{d^{2}}{dr^{2}}\phi(r)\bigr)f(r) - \frac{2\phi(r)f(r)\bigl(\tfrac{d}{dr}\Sigma(r)\bigr)^{2}}{\Sigma(r)^{2}} \\
& - \frac{4\bigl(\tfrac{d}{dr}\Sigma(r)\bigr)f(r)\bigl(\tfrac{d}{dr}\phi(r)\bigr)}{\Sigma(r)} - \frac{2\phi(r)\bigl(\tfrac{d}{dr}\Sigma(r)\bigr)\bigl(\tfrac{d}{dr}f(r)\bigr)}{\Sigma(r)} \\
& - \frac{\omega\bigl(\tfrac{d}{dr}\phi(r)\bigr)^{2}f(r)}{\phi(r)} - \bigl(\tfrac{d}{dr}f(r)\bigr)\bigl(\tfrac{d}{dr}\phi(r)\bigr) + \frac{2\phi(r)}{\Sigma(r)^{2}} + 16\pi\int \mathcal{L}'(r)\,dr.
\end{aligned} \tag{33}
\end{equation}
Figures \ref{V_SV} and \ref{V_Bardeen} illustrate the potential function $V(r)$ plotted against $r$  for the Simpson–Visser and Bardeen-type models, respectively.

\section{Conclusions}

In this study we have presented a unified framework for describing regular black holes within the BD theory.
By coupling the BD scalar field \(\phi(r)\) to a nonlinear electrodynamic source in the absence of ordinary matter, the BD field equations were derived. Subtracting the temporal and radial components of the field equations yielded a second-order differential equation for the scalar field, which, under the assumption that the field remains finite at infinity, led to an exact and explicit solution. This solution shows that the scalar field is regular, positive, and well defined throughout the spacetime, provided that \(\omega\neq-1\) and \(\omega>-\tfrac{3}{2}\); within this range, the effective gravitational coupling \(G_{\rm eff}\sim 1/\phi(r)\) also takes physically reasonable values.

The analysis of the null energy condition, both outside and inside the event horizon, for the Simpson--Visser and Bardeen-type models showed that this condition is systematically violated. The key point is that the electrodynamic Lagrangian \(\mathcal{L}(\mathcal{F})\) does not appear in the resulting expressions for \(\rho+p_{r}\); in other words, the sole agent responsible for the violation of the energy conditions is the scalar field. This scalar field plays the role of a ``phantom'' field and relieves ordinary matter of the burden of supplying the energy-condition-violating material. From the perspective of Mach's principle, it is precisely this scalar field that enforces the regular geometry and causal structure of the spacetime.

The examination of the Morris--Thorne traversable wormhole as an illustrative example in the context of BD gravity showed that, for \(a>2m\), the violation of the null energy condition is explicitly visible, and this violation guarantees that the throat remains open and two-way passage is possible. The analysis of the Lagrangian function \(\mathcal{L}(r)\) and the potential \(V(r)\)---obtained by subtracting the field equations and performing numerical integration---clarified the qualitative behaviour of these quantities within the admissible parameter ranges and demonstrated that the potential can be expressed as a combination of known functions together with an integral function.

The results of this study indicate that the BD gravity, as the simplest prototype of scalar--tensor theories, provides a natural and coherent setting for realizing regular geometries: the scalar field simultaneously guarantees the regularity of the geometry, violates the energy conditions in such a way that the wormhole throat remains open, and, from the viewpoint of Mach's principle, plays a fundamental role in the gravitational structure. This framework can serve as a starting point for future phenomenological investigations.

\section*{Declaration of competing interest:}
The authors declare that they have no known competing financial interests or
personal relationships that could have appeared to influence the work reported in this paper.

\section*{Data availability statement:}
No data was used for the research described in the article.


\end{document}